\documentclass[letterpaper,twocolumn,10pt]{article}
\usepackage{usenix2019_v3}

\usepackage{amsmath}
\usepackage{amssymb}
\usepackage{amsfonts}
\usepackage{booktabs}
\usepackage{graphicx}
\usepackage{flafter}
\usepackage{xspace}
\usepackage{enumitem}
\usepackage{xcolor}
\usepackage{tikz}
\usetikzlibrary{arrows.meta,shapes.geometric}
\usepackage{fontawesome5}
\usepackage{listings}
\lstdefinestyle{ptxstyle}{
  basicstyle=\ttfamily\fontsize{6.5}{7.5}\selectfont,
  numbers=left,
  numberstyle=\tiny\color{gray},
  numbersep=5pt,
  xleftmargin=1.4em,
  frame=tb,
  framerule=0.6pt,
  aboveskip=2pt,
  belowskip=2pt,
  columns=fixed,
  basewidth=0.5em,
  keepspaces=true,
  morecomment=[l][\color{black!50}]{//},
  moredelim=[is][\color{blue!60!black}]{|}{|},
}
\usepackage{comment}
\usepackage{subcaption}
\setlist[itemize]{nosep,leftmargin=*}
\AtBeginDocument{%
  \setlength{\abovedisplayskip}{3.5pt plus 1.5pt minus 1.5pt}%
  \setlength{\belowdisplayskip}{3.5pt plus 1.5pt minus 1.5pt}%
}

\usepackage{titling}
\newcommand{\sys}{\textsc{Edro}\xspace}
\newcommand{\para}[1]{\smallskip\noindent\textbf{#1}~}

\usepackage[textsize=tiny,textwidth=0.6in]{todonotes}
\begin{document}

\title{%
{\Large \bf \sys: Microsecond-Scale Memory Bandwidth Control on Shared GPUs}
}

\author{
  Xiayang Jin,
  Yawen Wang$^{\dagger}$,
  Francis Y. Yan\\[4pt]
  \textit{
    University of Illinois Urbana-Champaign,
    $^{\dagger}$Google
  }
}

\date{}

\maketitle

\begin{abstract}
Co-locating LLM workloads can improve GPU utilization
by allowing a best-effort (background) workload to
consume resources left idle by a
latency-critical (primary) workload.
Existing systems protect the primary workload
from interference by isolating compute resources and memory capacity,
but they control memory bandwidth only statically or indirectly.
As a result, they cannot react to \emph{microsecond-scale} 
bandwidth demand fluctuations within and across kernels, 
forcing conservative provisioning 
to meet service-level objectives (SLOs) 
and leaving GPU resources underutilized.

We present \sys, a serving system
for co-located LLM workloads
that brings network congestion-control principles
to GPU memory bandwidth management.
At its core is a microsecond-scale memory bandwidth control
mechanism with two key components:
(1) a persistent on-GPU contention sensor
that continuously issues small memory probes
and signals contention when probe latency exceeds
a contention threshold;
and
(2) a software memory gate
injected into background kernels that
immediately throttles background memory traffic
upon contention detection.
These components form an on-GPU feedback loop
\emph{within} each serving step,
mitigating bandwidth contention at microsecond granularity.

To accommodate load variations \emph{across}
serving steps, \sys also incorporates
a host-side, SLO-aware resource allocation policy.
For each step, this policy dynamically adjusts
both the bandwidth contention threshold and
the compute partition between workloads
to satisfy the primary workload SLO
while maximizing background throughput.

Across three LLM co-location
scenarios---decode with fine-tuning,
prefill and decode, and multi-model
inference---we demonstrate that \sys improves background
throughput by up to 4.3$\times$ over dynamic compute-partitioning baselines
while consistently meeting the primary workload's SLO.
\end{abstract}

\section{Introduction}
\label{sec:intro}

Large language model (LLM) serving has become a primary
driver of datacenter GPU demand, making high hardware
utilization essential to controlling serving costs.
However, an individual workload rarely saturates all
GPU resources simultaneously,
allowing workloads with different resource bottlenecks
to share a GPU with limited interference.
Recent systems exploit this opportunity by
running fine-tuning with inference~\cite{harli,flexllm},
co-locating prefill and decode~\cite{muxwise,semipd},
and serving multiple LLMs on a single GPU~\cite{muxserve}.

These systems often co-locate a latency-critical
\emph{primary} workload
with a best-effort \emph{background} workload.
The primary workload is subject to a service-level
objective (SLO),
such as a target inter-token latency for decode,
whereas the background workload's progress can be measured
by throughput, such as
tokens per second in fine-tuning or batch inference.
Our goal is therefore to maximize background throughput while
satisfying the primary workload SLO.

Meeting this SLO requires protecting the
primary workload from interference.
While existing GPU-sharing mechanisms isolate
compute~\cite{mps,muxserve,muxwise,semipd,harli}
and memory capacity~\cite{prism},
they generally leave memory bandwidth shared and uncontrolled.
Consequently,
even when the primary workload receives sufficient compute
and memory to meet its SLO in isolation,
background memory traffic can still induce bandwidth contention
and cause SLO violations (\S\ref{sec:bg:sharing}).

To mitigate bandwidth contention,
existing approaches (\S\ref{sec:bg:existing}) are largely
static (e.g., hardware bandwidth partitioning~\cite{mig})
or indirect (e.g., via compute
partitioning~\cite{muxwise,semipd,harli,muxserve} or kernel
launching~\cite{orion,tally,lithos}).
However, our measurements reveal substantial,
\emph{microsecond-scale} bandwidth demand
fluctuations within and across kernels,
leaving 25--35\% of bandwidth capacity unused on average
(\S\ref{sec:bg:obs}).
Because existing approaches operate at coarser granularities,
they cannot exploit this transient headroom.
Instead, they must provision resources conservatively
for worst-case bandwidth contention,
underutilizing both memory bandwidth and compute.

This paper asks:
\emph{Can we control GPU memory bandwidth contention
between co-located LLM workloads
at microsecond granularity?}

Achieving such fine-grained control on commodity GPUs
poses two key challenges.
First, \emph{sensing} (\S\ref{sec:chal:sensing}).
Commodity GPUs expose no runtime counters
for monitoring memory bandwidth utilization,
and inferring bandwidth demand from workload
execution is unreliable.
Second, \emph{actuation} (\S\ref{sec:chal:actuation}).
GPUs lack hardware support for directly
throttling or prioritizing memory traffic
(such as programmable rate limiters or priority queues),
and host-side control is too slow to react
to microsecond-scale traffic bursts.

We address these challenges with \textbf{\sys},
a serving system featuring microsecond-scale memory
bandwidth control for co-located workloads.
We achieve this by adapting principles
from decades of network congestion-control
research to GPU memory bandwidth management.

\textit{$\diamond$ Insight 1:}
To tackle the sensing challenge,
\sys builds on delay-based congestion
control~\cite{vegas,timely,swift,copa},
which uses latency as a congestion signal.
\sys realizes this idea by running a lightweight, persistent
\emph{contention sensor} on the GPU (\S\ref{sec:mech:sensor}).
The sensor continuously issues small memory probes
to measure real-time memory queuing delay,
signaling bandwidth contention
when probe latency crosses a contention threshold.
This sensor is highly efficient: on an H100, it occupies only two SMs,
consumes less than 0.01\% of peak bandwidth,
and produces each latency sample in under 0.5\,\textmu s.
The contention threshold
is configurable: lowering it signals contention earlier,
whereas raising it tolerates greater bandwidth pressure.
As we show below, dynamically adapting this
threshold is a key factor in SLO attainment.

\textit{$\diamond$ Insight 2:}
To address the actuation challenge,
\sys draws on ``scavenger'' congestion
control~\cite{nice,ledbat,proteus},
which makes background flows delay-sensitive
so they promptly yield to foreground traffic
and avoid congestion without network support.
\sys realizes this idea by injecting
an efficient software \emph{memory gate} into
background kernels (\S\ref{sec:mech:gate}).
When the sensor detects bandwidth contention,
the gate immediately throttles background memory accesses
by pausing memory-issuing warps in background kernels;
when contention subsides, the gate allows them to resume.
Importantly, the gate takes effect quickly:
on an H100, background bandwidth consumption drops within
3--5\,\textmu s after the gate closes.
To deploy the gate transparently,
\sys uses PTX rewriting to inject gate checks automatically,
avoiding source-code or CUDA-graph changes to the
background workload (\S\ref{sec:mech:ptx}).

Together, the sensor and gate form an on-GPU feedback
loop---our \textbf{bandwidth control
mechanism}---that detects bandwidth contention at runtime
and throttles background memory traffic
on microsecond timescales.
Under a fixed contention threshold,
this mechanism enables \sys to regulate memory bandwidth
continuously \emph{within} each serving step.
However, to accommodate load variations \emph{across} steps,
both the contention threshold
and the compute partition
must adapt dynamically, as they jointly
shape the tradeoff between
primary workload latency and background throughput.

To this end, \sys also incorporates
a host-side, SLO-aware \textbf{resource allocation policy}
that jointly manages compute resources
and memory bandwidth between serving steps.
Given current load conditions, \sys predicts primary
workload latency and background throughput
for each candidate pair of contention threshold and compute partition,
then selects the configuration
that maximizes background throughput
while satisfying the primary workload SLO (\S\ref{sec:policy}).

We evaluate \sys
across three representative co-location scenarios:
decode with fine-tuning,
prefill and decode,
and multi-model inference (\S\ref{sec:eval}).
While consistently meeting the primary workload's SLO,
\sys increases background throughput
by up to 4.3$\times$ over Harli~\cite{harli}
for background LLM fine-tuning,
by up to 3.0$\times$ over MuxWise~\cite{muxwise}
for prefill--decode co-location,
and by up to 1.9$\times$ over dynamic compute partitioning
for multi-model inference.

\section{Background and Motivation}
\label{sec:bg}

\subsection{GPU Sharing and Bandwidth Interference}
\label{sec:bg:sharing}

Modern datacenter GPUs provide software primitives to isolate compute and memory capacity among co-located workloads. Compute can be partitioned spatially at the streaming multiprocessor (SM) level using NVIDIA Multi-Process Service (MPS) or CUDA green contexts~\cite{muxserve,muxwise,semipd,harli}, which bind a workload's processes or streams to a subset of SMs. Memory capacity can be managed either through static per-tenant reservations or elastic memory pools~\cite{prism}.

\begin{figure}[!htbp]
\centering
\includegraphics[width=0.92\columnwidth]{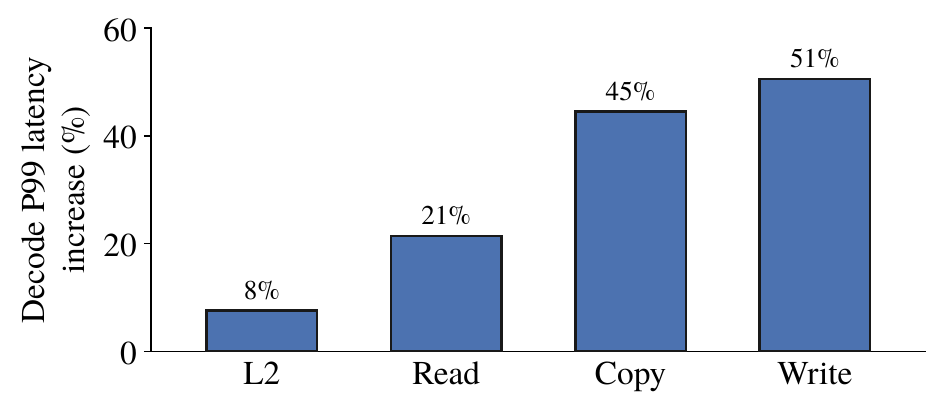}
\caption{P99 decode latency slowdown of Qwen3.5-9B on H100 (92 SMs, relative to running alone) when co-running a synthetic background kernel on 40 disjoint SMs issuing L2-only, HBM-read, HBM-copy, or HBM-write traffic. Even with disjoint SM partitions, background traffic can severely slow down primary decoding.}
\label{fig:bg:interference}
\end{figure}

In contrast, memory bandwidth is shared without dynamic isolation. All global memory accesses go through a shared L2 cache and enter a throughput-oriented memory controller, whose arbitration policy is opaque and exposes neither priorities nor rate limits. As a result, compute partitioning does not insulate a primary workload from co-running memory traffic. Requests from background kernels running on disjoint SMs still contend in the shared memory controller and delay the primary workload's memory accesses, as quantified in Figure~\ref{fig:bg:interference}. Although restricting bandwidth-bound decoding to 92 of 132 SMs alone adds under 2\% to P99 latency, background global memory traffic on the remaining 40 disjoint SMs slows it down by 21--51\%, versus 8\% for L2-only traffic.

\subsection{Limitations of Existing Bandwidth Control}
\label{sec:bg:existing}

Effective bandwidth control for co-located LLM workloads requires three properties:
\begin{itemize}
\item \textbf{Direct:} Regulates memory traffic directly rather than using compute allocation as an indirect proxy.
\item \textbf{Fine-grained:} Adapts dynamically at microsecond timescales to cross-kernel and intra-kernel bandwidth fluctuations.
\item \textbf{Transparent:} Requires no application source-code or GPU driver modifications and preserves CUDA graphs.
\end{itemize}
Table~\ref{tab:bg:comparison} compares existing GPU-sharing approaches against these properties; none satisfies all three.

\begin{table*}[t]
\centering
\footnotesize
\renewcommand{\arraystretch}{0.95}
\setlength{\tabcolsep}{3.5pt}
\begin{tabular}{@{}lp{9.4cm}ccc@{}}
\toprule
\textbf{Class of work} & \textbf{Examples} & \textbf{Direct} & \textbf{Fine-grained} & \textbf{Transparent} \\
\midrule
Step-level compute partitioning & MuxWise~\cite{muxwise}, Harli~\cite{harli}, semi-PD~\cite{semipd}, MuxServe~\cite{muxserve} & No & No & Yes \\
Kernel-level scheduling & Orion~\cite{orion}, REEF~\cite{reef}, Paella~\cite{paella}, TGS~\cite{tgs}, BLESS~\cite{bless}, Tally~\cite{tally}, XSched~\cite{xsched}, LithOS~\cite{lithos}, ZipBatch~\cite{zipbatch} & No & Partial & No \\
Static hardware partitioning & NVIDIA MIG~\cite{mig} & Yes & No & Yes \\
DRAM channel coloring & FGPU~\cite{fgpu}, SGDRC~\cite{sgdrc} & Yes & No & No \\
\midrule
\textbf{On-GPU bandwidth gating} & \textbf{\sys (Ours)} & \textbf{Yes} & \textbf{Yes} & \textbf{Yes} \\
\bottomrule
\end{tabular}
\caption{Comparison of GPU-sharing and bandwidth-control approaches against the three target properties.}
\label{tab:bg:comparison}
\end{table*}

\para{Step-level compute partitioning.}
Co-location systems such as MuxWise~\cite{muxwise}, Harli~\cite{harli}, semi-PD~\cite{semipd}, and MuxServe~\cite{muxserve} adjust compute partitions at serving-step or coarser boundaries. Because partitioning occurs outside kernel execution, they remain transparent and compatible with CUDA graphs. However, compute allocation is a blunt, indirect proxy for bandwidth: even a small background compute partition can generate heavy memory bursts and inflate the primary workload's tail latency. Capping worst-case bandwidth interference therefore forces these systems to shrink the background SM share conservatively. As a result, substantial compute capacity remains stranded in the primary workload's partition even though the primary workload does not need it, limiting background throughput and undermining the benefit of co-locating complementary workloads.

\para{Kernel-level scheduling.}
Systems such as Orion~\cite{orion}, REEF~\cite{reef}, Paella~\cite{paella}, TGS~\cite{tgs}, BLESS~\cite{bless}, Tally~\cite{tally}, XSched~\cite{xsched}, LithOS~\cite{lithos}, and ZipBatch~\cite{zipbatch} intercept kernel launches for finer temporal or spatial sharing, but still control bandwidth only indirectly via launch admission, kernel slicing, or per-kernel compute quotas. They also face three limitations: (1) per-launch interception conflicts with CUDA graphs (disabling graphs slows decoding by 2--4$\times$, \S\ref{sec:chal:sensing}, whereas treating a graph as an opaque unit loses fine-grained control~\cite{orion,tgs,tally,xsched,lithos,bless,vitamine}); (2) launch-boundary decisions cannot adapt to intra-kernel bandwidth variations; and (3) several designs require custom compilers or serving stacks~\cite{reef,paella,zipbatch}, sacrificing transparency.

\para{Static and coarse-grained bandwidth partitioning.}
NVIDIA MIG~\cite{mig} statically divides SMs, L2 cache, and HBM channels in hardware. It takes seconds to reconfigure instances because active workloads must be drained and torn down, preventing dynamic reclamation of transient bandwidth headroom. Software DRAM channel coloring (FGPU~\cite{fgpu}, SGDRC~\cite{sgdrc}) similarly partitions channels at coarse, largely static granularity (reconfiguration requires reallocating memory pages) and sacrifices transparency by requiring modified drivers and control over both workloads' memory layouts.

\para{Batch-level co-serving.}
A distinct line of work, such as FlexLLM~\cite{flexllm} (inference with fine-tuning), ConServe~\cite{conserve} (online with offline inference), and Sarathi-Serve~\cite{sarathi} (prefill with decode), co-serves workloads inside a single engine by batching tokens from the same model together. While this avoids redundant weight reads, it is restricted to single-engine, same-model deployments. Furthermore, for prefill and decode co-location, batching both phases into one iteration can still stall decode latency under tight SLOs, motivating recent spatial co-location systems~\cite{muxwise,semipd,nexus}. Because spatial GPU sharing supports a much broader range of deployments (including independent processes, different models, and distinct frameworks), \sys targets general spatial co-location.

\subsection{Observation: Microsecond-Scale Bandwidth Fluctuations}
\label{sec:bg:obs}

\begin{figure}[!htbp]
\centering
\includegraphics[width=0.95\columnwidth]{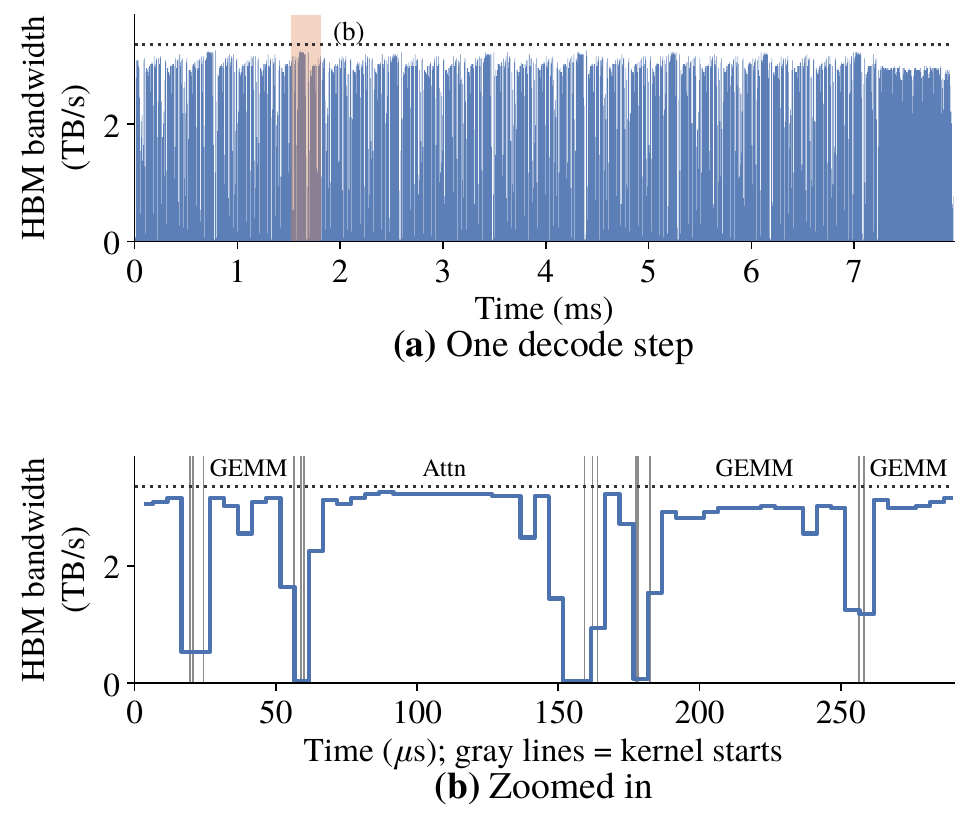}
\caption{Microsecond-scale HBM bandwidth dynamics during a Qwen3.5-9B decode step on H100 (batch size 16, context length 4096): (a) full decode step leaving roughly 35\% of bandwidth unused on average; (b) zoomed-in interval showing variations both across and within kernels.}
\label{fig:bg:fluctuation}
\end{figure}

To understand how memory bandwidth fluctuates within a serving step and how much transient headroom it leaves for co-location, we profile standalone LLM decoding offline on an H100 using NVIDIA Nsight Systems, sampling DRAM read and write hardware counters at 200\,kHz. As shown in Figure~\ref{fig:bg:fluctuation}(a), even bandwidth-bound decoding does not sustain bandwidth utilization continuously. Bandwidth usage rises and falls sharply on a microsecond timescale, averaging roughly 65--75\% across a step and leaving about 25--35\% unused.

Zooming into a short interval (Figure~\ref{fig:bg:fluctuation}(b)) shows that these fluctuations happen at two levels:
\begin{itemize}
\item \textbf{Across kernels.} A decode step runs hundreds of small kernels with widely varying arithmetic intensities, creating tens-of-microseconds low-bandwidth windows between memory-heavy operations.
\item \textbf{Within individual kernels.} Even a single bandwidth-bound kernel does not draw constant bandwidth across its execution. Typically, bandwidth usage ramps up when dispatching the thread blocks, alternates between memory loads and computation in the mainloop, and drops off at the end as thread blocks finish unevenly.
\end{itemize}

Additionally, in multi-GPU tensor-parallel or expert-parallel serving, collective communication and straggler waits introduce further low-bandwidth intervals within each step.

Because bandwidth demand varies rapidly both across and within kernels, treating it statically is inherently suboptimal. Just as bursty flows sharing a network link require fine-grained congestion control, reclaiming unused bandwidth without slowing down primary workloads requires a direct, fine-grained, and transparent bandwidth control mechanism.

\section{Challenges and Insights}
\label{sec:challenges}

Realizing direct, fine-grained, and transparent bandwidth control on commodity GPUs poses two challenges: \emph{sensing} contention and \emph{actuating} throttling at microsecond granularity.

\subsection{Contention Sensing}
\label{sec:chal:sensing}

Three natural sensing strategies fail on commodity GPUs:
\begin{itemize}
\item \textbf{No device-accessible hardware counters.} Commodity GPUs do not expose bandwidth counters to on-GPU workloads. Host-side telemetry such as NVML operates at millisecond timescales, while high-frequency profiling interfaces such as CUPTI stream samples to the CPU for decoding, making them unusable for microsecond-scale on-GPU control.
\item \textbf{Invisibility under CUDA graphs.} Modern LLM serving engines replay each serving step as an opaque CUDA graph, hiding per-kernel progress. In our profiling of Qwen3.5-9B decoding on H100, disabling CUDA graphs degrades decode latency by 2--4$\times$, while inserting lightweight stream writes after each operator to emit progress signals slows decoding by up to 20--30\%. 
\item \textbf{Unpredictable kernel timing.} Offline timeline prediction also fails due to noisy GPU execution timing. In the same H100 profiling, even across consecutive replays of the exact same CUDA graph with identical inputs, kernel start times drift by up to 1\,ms within a single replay, orders of magnitude larger than the tens-of-microseconds low-bandwidth windows (median $\sim$20\,\textmu s); dynamic batch sizes and context lengths worsen this drift.
\end{itemize}

\para{Insight 1: Delay-based contention sensing.}
Inspired by delay-based network congestion control~\cite{vegas,timely,swift,copa}, we sense bandwidth contention directly on the GPU via uncached global memory latency. Because heavy bandwidth demand queues in the memory controller and spikes read latency, a lightweight persistent on-GPU probe can detect contention at microsecond resolution without hardware counters, primary-workload signals, or offline prediction (\S\ref{sec:mech:sensor}).

\subsection{Microsecond-Scale Actuation}
\label{sec:chal:actuation}

Enforcing microsecond-scale bandwidth throttling faces two obstacles:
\begin{itemize}
\item \textbf{No hardware memory-controller support.} Unlike CPUs with hardware memory-bandwidth throttling~\cite{memguard}, commodity GPUs expose neither priority queues nor programmable rate limiters in the memory controller.
\item \textbf{Host-side control is too slow.} Without hardware arbitration, issuing control decisions from the CPU over PCIe to reconfigure partitions or throttle kernel launches incurs tens of microseconds to milliseconds of latency, missing $\sim$20\,\textmu s low-bandwidth windows.
\end{itemize}

\para{Insight 2: Direct software-defined bandwidth control on the workload side.}
Drawing on ``scavenger'' congestion control~\cite{nice,ledbat,proteus}, where background flows yield to foreground traffic at the sender without network priority support, we regulate bandwidth on the workload side in software. Because each SM keeps only a bounded volume of memory transactions in flight, pausing background warps from issuing global memory accesses drains outstanding requests and releases bandwidth within microseconds, without hardware support or changes to the primary workload (\S\ref{sec:mech:gate}).

\section{Mechanism Design: Microsecond-Scale Bandwidth Control}
\label{sec:mech}

\begin{figure*}[t]
\centering
\definecolor{mechBlue}{HTML}{2B5EA7}
\definecolor{mechBlueFill}{HTML}{EAF1FB}
\definecolor{mechBlueInk}{HTML}{1B3F75}
\definecolor{polViolet}{HTML}{7E619C}
\definecolor{polVioletFill}{HTML}{F3EFF7}
\definecolor{polVioletInk}{HTML}{513A6B}
\definecolor{priGreen}{HTML}{568F69}
\definecolor{priGreenFill}{HTML}{EFF5F1}
\definecolor{priGreenInk}{HTML}{2F5C40}
\definecolor{bgBrown}{HTML}{7E5A3C}
\definecolor{bgBrownFill}{HTML}{F2ECE5}
\definecolor{bgBrownInk}{HTML}{4E3620}
\definecolor{neutralGray}{HTML}{7A7A7A}
\definecolor{priSlateInk}{HTML}{1E293B}
\definecolor{hbmFill}{HTML}{E6E6E6}
\definecolor{hbmEdge}{HTML}{5A5A5A}
\definecolor{hbmInk}{HTML}{3A3A3A}
\definecolor{zoneFill}{HTML}{FFFFFF}
\definecolor{zoneEdge}{HTML}{A3A3A3}

\begingroup\hypersetup{hidelinks}%
\providecommand{\mgicon}[1]{\scalebox{0.85}{#1}}%
\resizebox{\textwidth}{!}{%
\begin{tikzpicture}[
  x=1cm, y=0.88cm,
  font=\sffamily,
  >={Triangle[width=4pt,length=3.6pt]},
  arr/.style={->, line width=1.0pt, >={Triangle[width=4pt,length=3.6pt]}},
  box/.style={rounded corners=3.5pt, align=center, inner sep=2pt},
  edgeLbl/.style={font=\sffamily\scriptsize, inner sep=1.5pt},
]

\draw[fill=zoneFill, draw=zoneEdge, line width=0.7pt, rounded corners=4pt]
  (0.0, 4.46) rectangle (11.4, 5.58);
\node[anchor=west, font=\sffamily\footnotesize, text=priSlateInk]
  at (0.18, 5.38) {\mgicon{\faServer}~Host};

\node[font=\sffamily\scriptsize, text=priSlateInk, align=center]
  at (1.17, 4.94) {SLO, load};
\draw[arr, draw=priSlateInk] (1.76, 4.94) -- (2.28, 4.94);

\node[box, draw=polViolet, fill=polVioletFill, line width=0.7pt,
      minimum width=4.78cm, minimum height=0.50cm,
      font=\sffamily\footnotesize, text=polVioletInk]
  (policy) at (4.70, 4.94) {\mgicon{\faSlidersH}~Resource Allocation Policy~(\S\ref{sec:policy})};

\node[box, draw=mechBlue, fill=mechBlueFill, line width=0.7pt,
      minimum width=3.80cm, minimum height=0.50cm,
      font=\sffamily\footnotesize, text=mechBlueInk]
  (ptx) at (9.34, 4.94) {\mgicon{\faCode}~PTX Rewriter~(\S\ref{sec:mech:ptx})};

\draw[fill=zoneFill, draw=zoneEdge, line width=0.7pt, rounded corners=4pt]
  (0.0, 0.54) rectangle (11.4, 4.02);
\node[anchor=west, font=\sffamily\footnotesize, text=priSlateInk]
  at (0.18, 3.82) {\mgicon{\faMicrochip}~GPU};

\draw[arr, draw=polViolet] (3.18, 4.66) -- (3.18, 4.03);
\node[edgeLbl, anchor=west, text=polVioletInk]
  at (3.26, 4.24) {compute partition $B$};

\draw[arr, draw=polViolet] (6.24, 4.66) -- (6.24, 3.59);
\node[edgeLbl, anchor=west, text=polVioletInk]
  at (6.32, 4.24) {threshold $\theta$};

\draw[arr, draw=mechBlue] (9.34, 4.66) -- (9.34, 3.59);
\node[edgeLbl, anchor=west, text=mechBlueInk]
  at (9.42, 4.24) {gated PTX};

\draw[fill=priGreenFill, draw=priGreen, line width=0.7pt, rounded corners=4pt]
  (0.16, 1.58) rectangle (5.66, 3.58);
\node[font=\sffamily\small\bfseries, text=priGreenInk]
  at (2.91, 2.76) {\mgicon{\faBolt}~Primary Workload};
\node[font=\sffamily\scriptsize, text=neutralGray]
  at (2.91, 2.38) {(Unmodified)};

\draw[fill=mechBlueFill, draw=mechBlue, line width=0.7pt, rounded corners=3pt]
  (5.90, 1.58) rectangle (6.58, 3.58);
\node[rotate=90, font=\sffamily\scriptsize, text=mechBlueInk]
  at (6.24, 2.58) {\mgicon{\faIcon{tachometer-alt}}~Sensor~(\S\ref{sec:mech:sensor})};

\draw[fill=bgBrownFill, draw=bgBrown, line width=0.7pt, rounded corners=4pt]
  (7.44, 1.58) rectangle (11.24, 3.58);
\node[font=\sffamily\footnotesize\bfseries, text=bgBrownInk]
  at (9.34, 3.30) {\mgicon{\faLayerGroup}~Background Workload};

\fill[mechBlue, opacity=0.06]
  (11.04, 2.86) -- (11.96, 5.3) -- (11.96, 0.74) -- (11.04, 1.82) -- cycle;
\draw[mechBlue, densely dashed, opacity=0.55, line width=0.7pt]
  (11.04, 2.86) -- (11.96, 5.3);
\draw[mechBlue, densely dashed, opacity=0.55, line width=0.7pt]
  (11.04, 1.82) -- (11.96, 0.8);

\draw[fill=mechBlueFill, draw=mechBlue, line width=0.7pt, rounded corners=3.5pt]
  (7.64, 1.82) rectangle (11.04, 2.86);
\node[font=\sffamily\footnotesize, text=mechBlueInk]
  at (9.34, 2.34) {\mgicon{\faDoorOpen}~Memory Gate~(\S\ref{sec:mech:gate})};

\draw[arr, draw=mechBlue] (6.58, 2.34) -- (7.63, 2.34);
\node[edgeLbl, anchor=south, text=mechBlueInk, font=\sffamily\scriptsize]
  at (7.00, 2.37) {open?};

\draw[arr, draw=priGreen] (2.91, 1.58) -- (2.91, 1.19);
\node[edgeLbl, anchor=west, text=priGreenInk]
  at (3.02, 1.39) {traffic};

\draw[<->, >={Triangle[width=4pt,length=3.6pt]}, draw=mechBlue, line width=1.0pt]
  (6.24, 1.57) -- (6.24, 1.19);
\node[edgeLbl, anchor=east, text=mechBlueInk]
  at (6.12, 1.39) {probe};

\draw[arr, draw=bgBrown] (9.34, 1.58) -- (9.34, 1.19);
\node[edgeLbl, anchor=east, text=bgBrownInk]
  at (9.22, 1.39) {controlled traffic};

\draw[fill=hbmFill, draw=hbmEdge, line width=0.7pt, rounded corners=3.5pt]
  (0.16, 0.68) rectangle (11.24, 1.18);
\node[font=\sffamily\footnotesize, text=hbmInk]
  at (5.70, 0.9) {\mgicon{\faMemory}~Shared GPU Memory};

\draw[fill=mechBlueFill, draw=mechBlue, line width=0.7pt, rounded corners=1.5pt]
  (1.55, 0.13) rectangle (1.83, 0.34);
\node[anchor=west, font=\sffamily\scriptsize, text=mechBlueInk]
  at (1.85, 0.22) {Bandwidth Control Mechanism~(\S\ref{sec:mech})};

\draw[fill=polVioletFill, draw=polViolet, line width=0.7pt, rounded corners=1.5pt]
  (6.5, 0.13) rectangle (6.78, 0.34);
\node[anchor=west, font=\sffamily\scriptsize, text=polVioletInk]
  at (6.8, 0.22) {Resource Allocation Policy~(\S\ref{sec:policy})};

\draw[fill=white, draw=mechBlue, line width=0.7pt, rounded corners=4pt]
  (11.96, 0.74) rectangle (17.82, 5.38);

\begin{scope}[yshift=-0.12cm]
\node[anchor=west, font=\sffamily\footnotesize, text=mechBlueInk]
  at (12.16, 5.26) {\mgicon{\faDoorOpen}~Memory Gate};

\draw[arr, draw=bgBrown] (13.62, 5.04) -- (13.62, 4.44);

\node[diamond, aspect=2.0, draw=mechBlue, fill=mechBlueFill, line width=0.7pt,
      inner sep=1.2pt, font=\sffamily\scriptsize, text=mechBlueInk]
  (gatechk) at (13.62, 3.92) {Gate open?};

\draw[arr, draw=neutralGray] (gatechk.east) -- (15.54, 3.92);
\node[edgeLbl, anchor=south, text=hbmInk, font=\footnotesize] at (14.99, 3.95) {\mgicon{\faTimes}};

\node[box, draw=neutralGray, fill=zoneFill, densely dashed, line width=0.7pt,
      minimum width=1.98cm, minimum height=0.60cm,
      font=\sffamily\scriptsize, text=priSlateInk]
  (sleep) at (16.54, 3.92) {\mgicon{\faPauseCircle}~\texttt{nanosleep}};

\draw[arr, draw=neutralGray, rounded corners=6pt]
  (sleep.north) -- (16.54, 4.76) -- (13.66, 4.76);

\draw[arr, draw=bgBrown] (gatechk.south) -- (13.62, 2.44);
\node[edgeLbl, anchor=east, text=bgBrownInk, font=\footnotesize] at (13.55, 3.26) {\mgicon{\faCheck}};

\fill[bgBrown] (13.62, 2.86) circle (1.6pt);
\draw[arr, draw=bgBrown, densely dashed, rounded corners=6pt]
  (13.62, 2.86) -- (16.54, 2.86) -- (16.54, 2.44);
\node[edgeLbl, anchor=north, text=bgBrownInk] at (15.10, 2.80) {async};

\node[box, draw=bgBrown, fill=bgBrownFill, line width=0.7pt,
      minimum width=1.98cm, minimum height=0.56cm,
      font=\sffamily\scriptsize, text=bgBrownInk]
  (tiles) at (13.62, 2.10) {\mgicon{\faTh}~Tile loads};

\node[box, draw=mechBlue, fill=mechBlueFill, line width=0.7pt,
      minimum width=1.98cm, minimum height=0.56cm,
      font=\sffamily\scriptsize, text=mechBlueInk]
  (prefetch) at (16.54, 2.10) {\mgicon{\faSync}~Prefetch gate};

\draw[arr, draw=bgBrown, rounded corners=6pt]
  (tiles.south) -- (13.62, 1.04) -- (12.26, 1.04) -- (12.26, 4.76) -- (13.58, 4.76);

\draw[arr, draw=bgBrown, densely dashed, rounded corners=6pt]
  (prefetch.south) -- (16.54, 1.34) -- (13.68, 1.34);
\fill[bgBrown] (13.62, 1.34) circle (1.6pt);
\end{scope}

\end{tikzpicture}%
}%
\endgroup
\caption{Overview of \sys. Left: \sys's bandwidth control mechanism combines a contention sensor, a memory gate, and a PTX rewriter to regulate bandwidth within each serving step under a threshold $\theta$, while a host-side resource allocation policy jointly selects the compute partition $B$ and threshold $\theta$ across serving steps. Right: the memory gate checks the prefetched gate state at each loop header, asynchronously prefetches the next gate state in parallel with tile loads when open, and pauses in a \texttt{nanosleep} loop when closed.}
\label{fig:mech:arch}
\end{figure*}
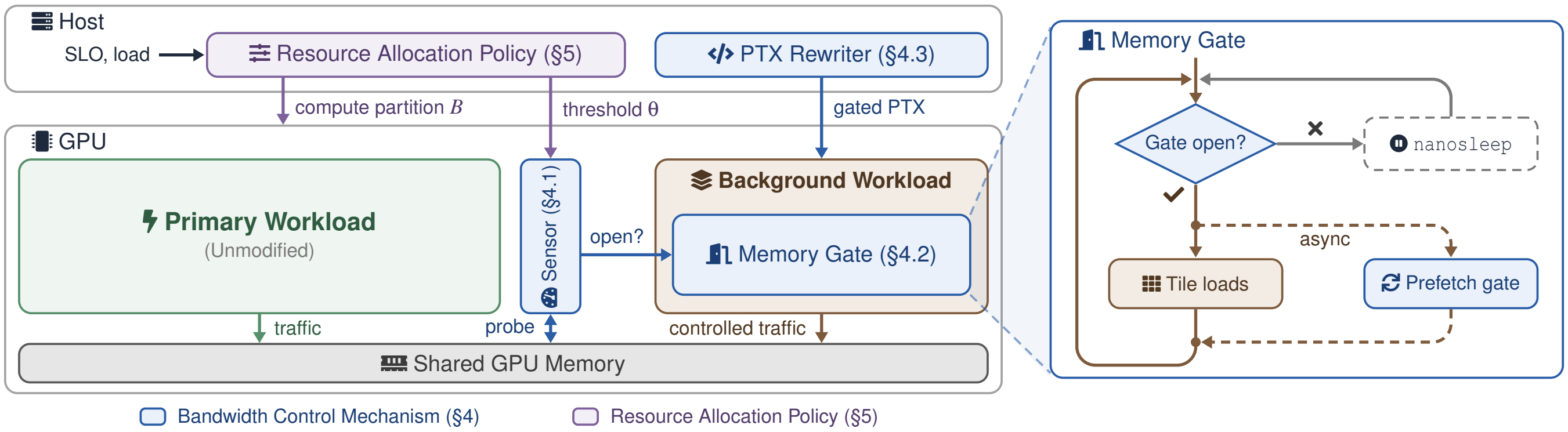

Guided by the insights in \S\ref{sec:challenges}, \sys separates microsecond-scale on-GPU bandwidth enforcement from millisecond-scale host-side control (Figure~\ref{fig:mech:arch}). On the GPU, \sys's bandwidth control mechanism comprises three components: 
(1) a lightweight \textbf{contention sensor} (\S\ref{sec:mech:sensor}) that continuously probes global memory latency and publishes a gate state in device memory whenever probe latency exceeds a threshold $\theta$;
(2) a software \textbf{memory gate} (\S\ref{sec:mech:gate}) that pauses memory-issuing warps in the background workload when the gate closes; 
and (3) an automatic \textbf{PTX rewriter} (\S\ref{sec:mech:ptx}) that injects the gate transparently into background kernels without modifying source code.
Above this mechanism, a host-side \textbf{resource allocation policy} (\S\ref{sec:policy}) dynamically sets $\theta$ alongside the compute partition $B$ based on current load conditions and the primary workload SLO.

\subsection{On-GPU Contention Sensor}
\label{sec:mech:sensor}

The sensor measures real-time bandwidth contention by timing uncached DRAM reads, running on a small dedicated partition (2 SMs on an H100, the minimum granularity of CUDA green contexts), launching one thread block per SM with two sensing warps each (four sensing warps in total) alongside one dedicated control warp.

In each sensing warp, a single thread (lane 0) repeatedly issues dependent 8-byte \texttt{ld.global.cg} loads to random addresses across a device-memory buffer larger than the L2 cache. This ensures that each probe bypasses L1 and minimizes L2 hits, reflecting global memory queueing latency, the same delay that slows down the primary workload's memory accesses. We use read probes over write or copy probes because they provide similar sensing accuracy while being simpler and faster.

\begin{figure}[!htbp]
\centering
\includegraphics[width=0.92\columnwidth]{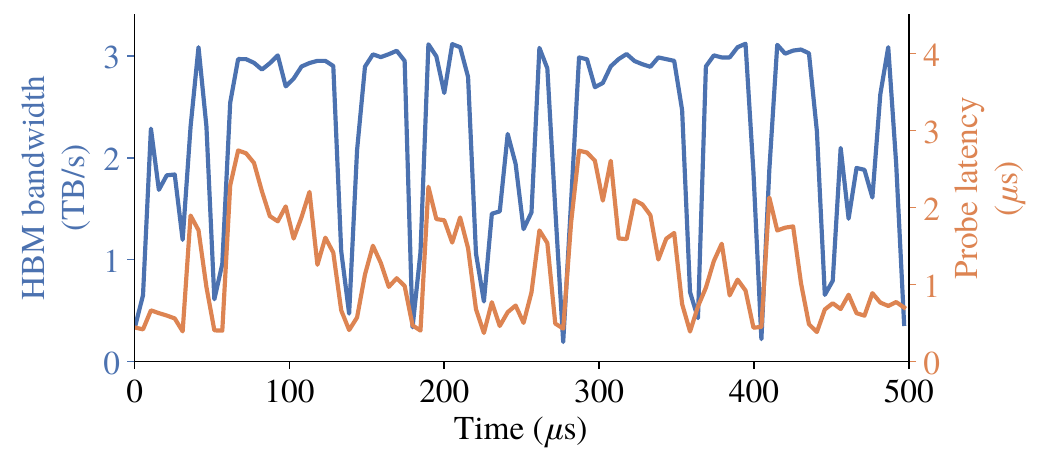}
\caption{Uncached on-GPU probe latency (right axis) closely tracks real-time HBM bandwidth utilization (left axis) during Qwen3.5-9B decoding on H100 (batch size 16, context length 4096).}
\label{fig:mech:probe}
\end{figure}

Each load is timed with \texttt{clock64()} for fine-grained, cycle-level resolution. The sensor produces a sample every $\sim$300--500\,ns on an uncontended GPU and $\sim$1--2\,\textmu s under heavy contention. Figure~\ref{fig:mech:probe} shows that these uncached probes closely track real-time bandwidth utilization fluctuations, providing a timely signal for contention control.

Because each sensing warp issues only 8 bytes per round trip, the sensor consumes less than 0.01\% of peak bandwidth and increases the standalone primary workload's P99 latency by under 1\% (\S\ref{sec:eval:overhead}). %

The dedicated control warp on the sensor partition averages the latest readings across all four sensing warps (filtering out isolated anomalies such as occasional L2 hits or DRAM refreshes) and compares this average latency against the contention threshold $\theta$ set by the policy. When probe latency rises above $\theta$, indicating active bandwidth contention, the control warp closes the gate immediately, and reopens it when latency drops below a lower hysteresis threshold (a fixed quantile offset below $\theta$ in the calibrated latency distribution) to avoid oscillation.

To prevent dozens of background SMs polling a single memory location from creating an L2 cache-line hotspot, the control warp writes the gate state (a 4-byte open/closed flag) to 32 cache-line-aligned replicas in device memory, shared across processes via CUDA IPC. Injected gate checks on each background SM poll only the replica indexed by its hardware SM identifier \texttt{\%smid mod 32}, keeping polling traffic lightweight and spread across L2 slices.

\subsection{Memory Gate}
\label{sec:mech:gate}

The memory gate throttles background memory traffic directly inside kernels based on the sensor's gate state, with $\theta$ controlling throttling aggressiveness.

\sys places gate checks at the granularity of memory-issuing loops, which typically correspond to tile-level global loads (and inserts a single check for short, loop-free kernels, \S\ref{sec:mech:ptx}). This granularity reacts within a few microseconds without the instruction overhead of checking every scalar load, while remaining much finer-grained than kernel or thread-block boundaries. Other warps in the thread block continue until the kernel's synchronization points, requiring no additional barriers.

As shown in Figure~\ref{fig:mech:arch} (right), \sys hides the gate-read latency by keeping it off the kernel's critical path. Each iteration issues a non-blocking read of the gate word and checks the value fetched in the previous iteration (adding one loop iteration, typically $\sim$1--2\,\textmu s, of delay). When the gate is open, the common path executes only a single compare and branch, adding +1.4\% overhead to CUTLASS~\cite{cutlass} GEMMs and $\le$0.3\% to FlashInfer~\cite{flashinfer} attention (\S\ref{sec:eval:overhead}).

When the gate closes, the warp jumps to an out-of-line wait loop that polls the gate word using PTX \texttt{nanosleep.u32}. Because paused warps stop issuing global accesses and hit L2 while polling, a closed gate leaves negligible residual impact on the primary workload's latency (+0.18\,pp P99 TBT, \S\ref{sec:eval:overhead}).

\begin{figure}[!htbp]
\centering
\includegraphics[width=0.92\columnwidth]{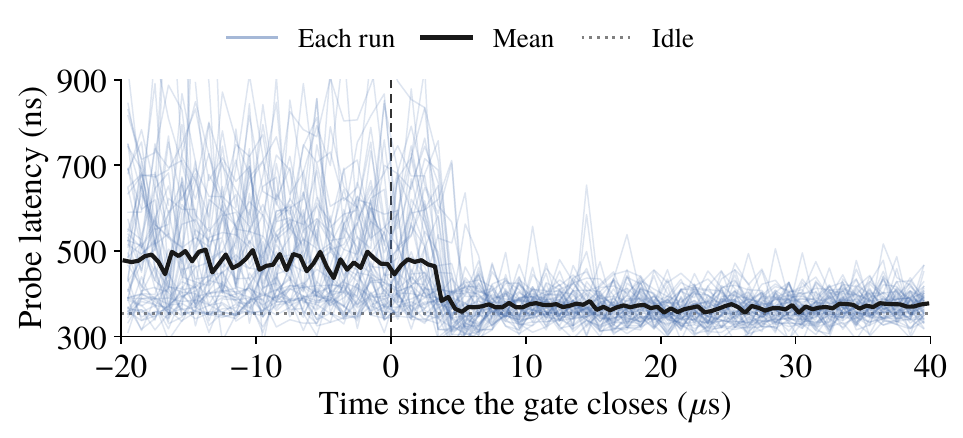}
\caption{On-GPU probe latency (across 50 runs) after the gate closes at random timestamps during Qwen3.5-9B prefill on H100 (chunk size 8192). Probe latency drops back to the idle level within 3--5\,\textmu s as background warps pause and in-flight global memory requests drain.}
\label{fig:mech:release}
\end{figure}

Because memory-issuing warps reach a loop check every few microseconds, background warps quickly observe when the gate closes and pause issuing global memory accesses. As shown in Figure~\ref{fig:mech:release}, probe latency drops back to the idle level within 3--5\,\textmu s after the gate closes. Together with microsecond-scale sensing, this end-to-end reaction time fits well inside the tens-of-microseconds low-bandwidth windows.

\subsection{Gate Injection via PTX Rewriting}
\label{sec:mech:ptx}

To keep \sys transparent to different workloads and applications, we inject the memory gate checks into background kernels automatically at the PTX level. Similar to prior PTX-rewriting frameworks~\cite{tally,gpuext}, this applies to any background kernel shipped with PTX, including Triton, FlashInfer, CUTLASS, and compiler-generated PyTorch kernels. Closed-source binary-only libraries such as cuBLAS are left uninstrumented.  
This is rarely restrictive in practice: the primary workload is never rewritten and continues using cuBLAS unmodified, while open-source kernels with PTX already cover the main operators used in background LLM workloads (\S\ref{sec:impl}). A potential extension to binary-only libraries is SASS-level rewriting, which we leave to future work.

For each PTX module, the rewriter declares a module-level pointer (\texttt{\_\_bwq\_gate}) to hold the gate buffer address and runs static control-flow analysis to locate natural loops that issue global memory instructions, including global loads, stores, atomics, \texttt{cp.async}, and TMA transfers. For each innermost memory-issuing loop, the rewriter inserts the asynchronous gate check at the loop header, as illustrated in Figure~\ref{fig:mech:ptx}. For loop-free kernels, it prefetches the gate at entry and inserts a single check before the first global store, hiding the gate-read latency behind the initial loads. Because these kernels are short, a single check suffices to block their writes until the gate reopens.

This design pairs naturally with modern warp-specialized GPU kernels (such as CUTLASS GEMMs and FlashAttention-3), which separate memory-issuing producer warps from compute consumer warps. Because only producer warps issue global memory loads, gating memory-issuing loops automatically instruments only those warps, which typically underutilize their registers and easily accommodate the gate state without spilling. Consequently, compute consumer warps remain untouched and run at full speed when the gate is open, and naturally wait on their pipeline barriers after finishing the current tile when the gate is closed. Moreover, because all threads in a warp independently poll the same replica of the gate word without extra barriers and resume together once contention subsides, the rewrite remains safe even inside divergent branches and preserves kernel semantics.

\begin{figure}[!htbp]
\centering
\begin{lstlisting}[style=ptxstyle]
|.visible .const .align 8 .u64 __bwq_gate;| // bound at load
.entry bg_kernel(...) {
  // compute gate replica address %addr and prefetch %v
$L_loop:                       // memory-issuing loop
  |setp.lt.s32   %p, %v, 1;|     // check prefetched gate
  |@%p bra       $BWQ_spin;|     // closed -> wait loop
|$BWQ_ret:|
  |ld.volatile.global.b32 %v, [%addr];| // prefetch for next iter
  cp.async / ld.global ...     // original tile loads
  @%loop bra    $L_loop;
  ret;
|$BWQ_spin:|                     // wait loop
  |nanosleep.u32 200;|
  |ld.volatile.global.b32 %v, [%addr];|
  |setp.lt.s32   %p, %v, 1;|
  |@%p bra       $BWQ_spin;|
  |bra.uni       $BWQ_ret;|
}
\end{lstlisting}
\caption{Simplified PTX rewriting example. Injected instructions (blue) check a prefetched gate value at the loop header and jump to an out-of-line \texttt{nanosleep} loop when the gate closes.}
\label{fig:mech:ptx}
\end{figure}

\section{Policy Design: Unified Compute and Bandwidth Control}
\label{sec:policy}

The mechanism in \S\ref{sec:mech} exposes a contention threshold $\theta$ for continuous microsecond-scale bandwidth control, but requires a policy to set $\theta$. In realistic co-location deployments under load variations, the policy must also adapt the compute partition. To this end, \sys incorporates a lightweight resource allocation policy that jointly controls compute and bandwidth across serving steps to maximize background throughput while meeting the primary workload's SLO.

\subsection{Problem Formulation}
\label{sec:policy:formulation}

At each step boundary, our controller coordinates two complementary knobs that act at different timescales. The first is the compute partition $B$, which specifies the compute share allocated to the background workload. Because $B$ is discrete and remains fixed within each step, it handles slow, step-level changes such as the primary workload's batch size and context length. The second is the contention threshold $\theta$, which specifies how aggressively the background workload draws memory bandwidth. Since the on-GPU sensor and gate enforce $\theta$ continuously within each step, it adapts to fast, intra-step variations in bandwidth contention.

Controlling both compute and bandwidth outperforms controlling compute alone for two reasons. First, because bandwidth control protects the primary workload from intra-step contention, the controller can safely allocate more compute to the background workload without violating the SLO. Second, because bandwidth control is continuous while the compute control is discrete, the controller can match the primary workload's SLO more precisely.

Finding the optimal $(B, \theta)$ can be naturally formulated as a joint optimization problem. Given a per-step tail latency SLO $T$ (e.g., P99 TBT) for the primary workload and current load conditions $s$ (e.g., active batch sizes and context lengths), the controller chooses $(B, \theta)$ to maximize predicted background throughput $P_B(\theta, s)$ while keeping predicted primary workload tail latency $Q_B(\theta, s)$ within $T$. 
Because both $Q_B(\theta, s)$ and $P_B(\theta, s)$ increase monotonically with $\theta$ (a looser threshold admits more background memory traffic), for any fixed partition $B$ the optimal threshold is simply the largest $\theta$ satisfying the SLO, denoted $\theta^*(B)$; the controller then selects the partition $B^*$ maximizing $P_B(\theta^*(B), s)$:
\begin{align}
\label{eq:policy:opt}
\theta^*(B) &= \max\{\theta : Q_B(\theta, s) \le T\}, \nonumber\\
B^* &= \arg\max\nolimits_B P_B(\theta^*(B), s).
\end{align}

\subsection{Controller Design}
\label{sec:policy:controller}

\para{Performance models.}
Existing co-location systems~\cite{muxwise,harli,bullet,nexus,muxserve} commonly model latency on each compute partition $B$ as a fitted function of load conditions $s$ (often linearly~\cite{muxwise,harli}). We extend this linear model to incorporate bandwidth control by making its coefficients functions of $\theta$:
\begin{equation}
\label{eq:policy:model}
Q_B(\theta, s) = a_{B,1}(\theta)\, s_1 + a_{B,2}(\theta)\, s_2 + \dots + d_B(\theta),
\end{equation}
where $s_1, s_2, \dots$ are load features in $s$, and each coefficient $a_{B,i}(\theta)$ and $d_B(\theta)$ is a piecewise-linear, monotonically non-decreasing function of $\theta$.

Similar to prior work~\cite{muxwise,harli}, the load features include the primary workload's batch size and total context length (plus new prefill tokens when it runs prefill), along with the background batch shape (e.g., new and cached prefill tokens for prefill, context length for other scenarios). Background throughput $P_B(\theta, s)$ takes the same form.

\para{Offline profiling and fitting.}
As in prior work~\cite{muxwise,harli,bullet,nexus,muxserve}, we collect short profiling traces (2.5--4\,GPU-hours per scenario, \S\ref{sec:eval:overhead}) across each partition $B$ while sampling $\theta$ over its effective range. We then use standard quantile regression~\cite{koenker1978regression} to fit $Q_B(\theta, s)$ to the target tail latency (e.g., P99), and least-squares regression to fit $P_B(\theta, s)$ to the measured background throughput.

\para{Online control.}
Before each step, the controller solves Equation~\ref{eq:policy:opt} in a few microseconds by looking up the fitted models. If no partition satisfies the SLO, the controller falls back to allocating all compute resources to the primary workload.

Note that unlike coarse-grained compute partitioning, where gaps between partitions can absorb small prediction errors, continuous control over $\theta$ operates right at the SLO limit $T$, and is more sensitive to prediction errors. To handle this, the controller adds an online correction term $c$ to the predicted latency ($Q_B(\theta, s) + c \le T$). Every batch, it checks whether it violates the SLO, increasing $c$ when violated and decreasing $c$ when satisfied.

In addition, because our controller has two knobs, different configurations can yield similar performance, such as a smaller compute partition with a looser threshold or a larger compute partition with a tighter threshold. As switching compute partitions incurs overhead while adjusting the threshold is free, the controller keeps the current partition whenever its predicted background throughput is within the model's prediction error (defined as the throughput model's held-out validation error, \S\ref{sec:eval:predictor}) of the best partition's throughput.

\section{Implementation}
\label{sec:impl}

We implement \sys in $\sim$1,200 lines of CUDA/C++ ($\sim$550 for the on-GPU contention sensor and $\sim$650 for the \texttt{LD\_PRELOAD} library) and $\sim$1,900 lines of Python (for the PTX rewriter, launch wrapper, and controller) integrated with SGLang~\cite{sglang} and PyTorch.

\para{Runtime architecture and cross-process state sharing.}
At runtime, \sys runs three processes sharing the GPU: an unmodified primary process, a background process launched through \sys's wrapper, and a lightweight controller process that runs the host-side policy and launches the on-GPU contention sensor. The controller shares the replicated gate buffer (\S\ref{sec:mech:sensor}) with the background process via CUDA IPC, and when the background process loads an instrumented kernel, the \texttt{LD\_PRELOAD} library binds its gate pointer to this buffer. For host-to-GPU control, the controller also allocates a device-memory control buffer where the policy asynchronously updates $\theta$ and the sensor's control warp reads from it.

\para{Transparent PTX rewriting and caching.}
Using the \texttt{LD\_PRELOAD} CUDA driver shim and a Triton compiler hook, \sys's wrapper intercepts any CUDA binary containing PTX on first module load or JIT compilation, invokes our static PTX rewriter (\S\ref{sec:mech:ptx}) to inject the asynchronous gate checks, and reassembles it with \texttt{ptxas} (taking a few milliseconds per kernel, \S\ref{sec:eval:overhead}). Rewritten binaries are cached on disk by content hash to avoid repeated rewriting. 

To ensure PTX availability without modifying background workloads' code, the wrapper automatically configures them to use PyTorch Inductor's CUTLASS backend for GEMMs and FlashInfer for attention. Together with other PTX-emitting kernels (e.g., Triton and compiler-generated PyTorch kernels), \sys instruments 97--99\% of background kernel execution time across our evaluated workloads, leaving only small built-in or binary-only kernels uninstrumented.

\para{Dynamic compute partitioning with CUDA green contexts.}
Following prior work~\cite{muxwise,nexus,harli}, \sys uses CUDA green contexts to partition GPU SMs into disjoint subsets, reserving 2 SMs for the sensor and dynamically splitting the rest between the primary and background workloads. At startup, it creates a green context and captures CUDA graphs for each candidate partition; on a partition switch, subsequent kernels are dispatched directly onto the target partition's stream without interrupting the on-GPU memory gate.

\section{Evaluation}
\label{sec:eval}

\newcommand{\placeFigEvalPD}{%
\begin{figure*}[!t]
\centering
\includegraphics[width=0.98\textwidth]{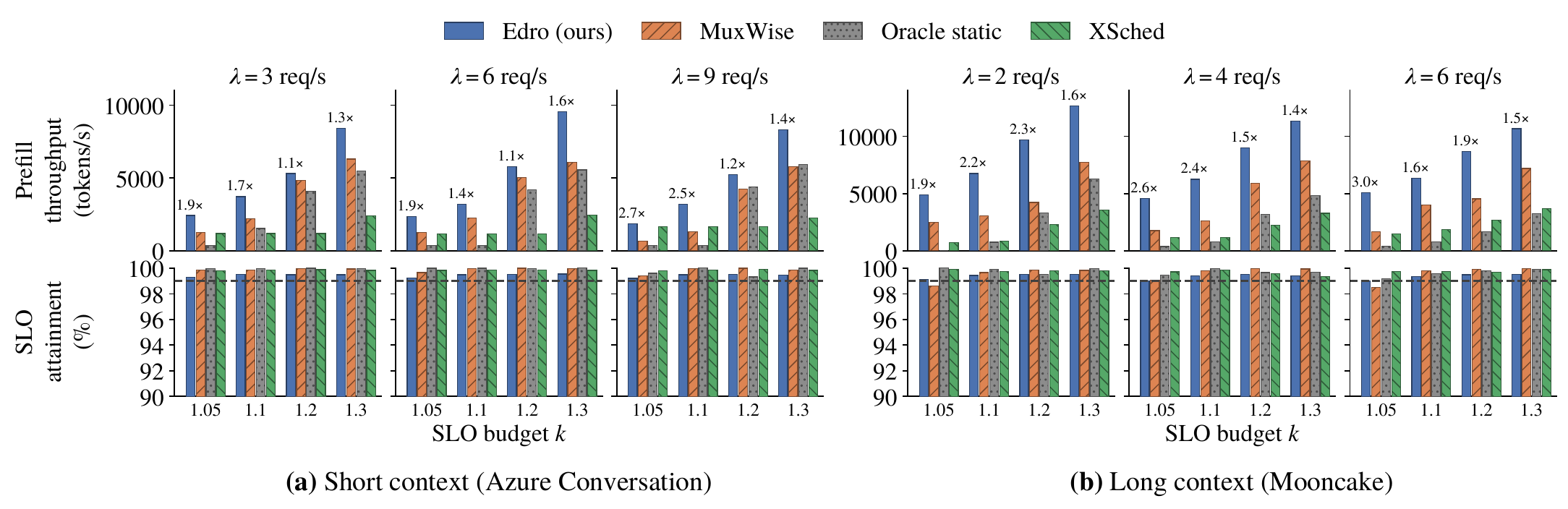}
\caption{End-to-end prefill--decode co-location on H100. Labels show \sys's gain over MuxWise; dashed line marks 99\% SLO attainment.}
\label{fig:eval:pd}
\end{figure*}%
}

\newcommand{\placeFigEvalTraining}{%
\begin{figure*}[!t]
\centering
\includegraphics[width=0.98\textwidth]{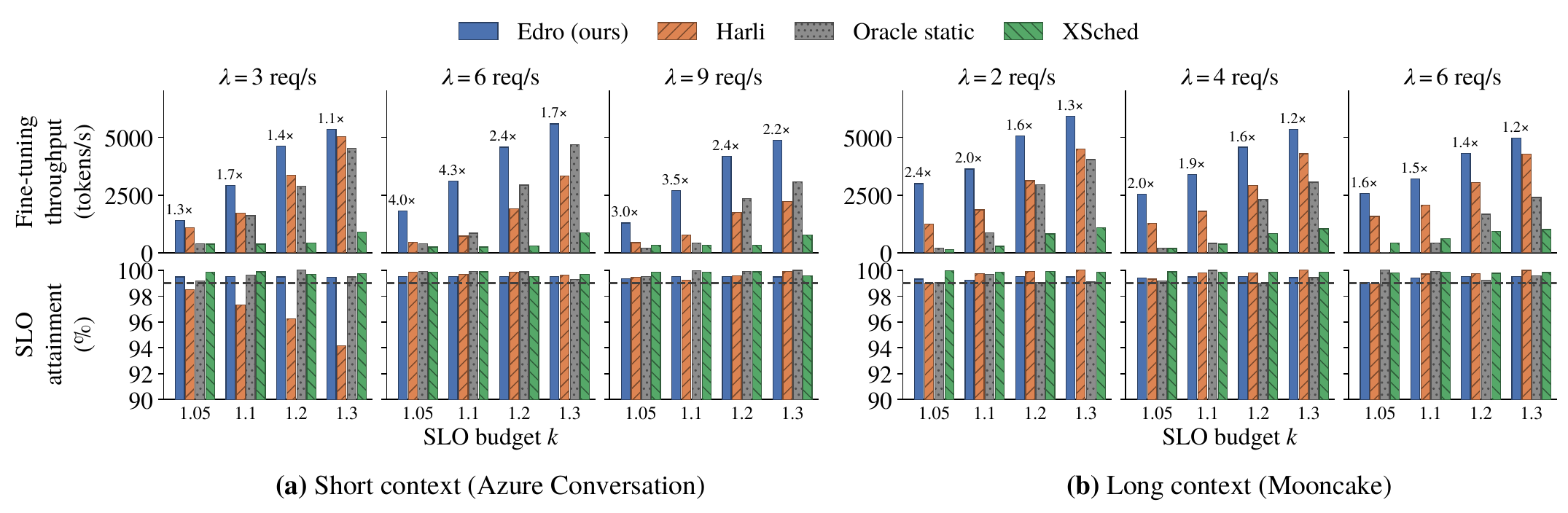}
\caption{End-to-end background LoRA fine-tuning on H100. Labels show \sys's gain over Harli; notation follows Figure~\ref{fig:eval:pd}.}
\label{fig:eval:training}
\end{figure*}%
}

\newcommand{\placeFigEvalMultiModel}{%
\begin{figure*}[!t]
\centering
\includegraphics[width=0.98\textwidth]{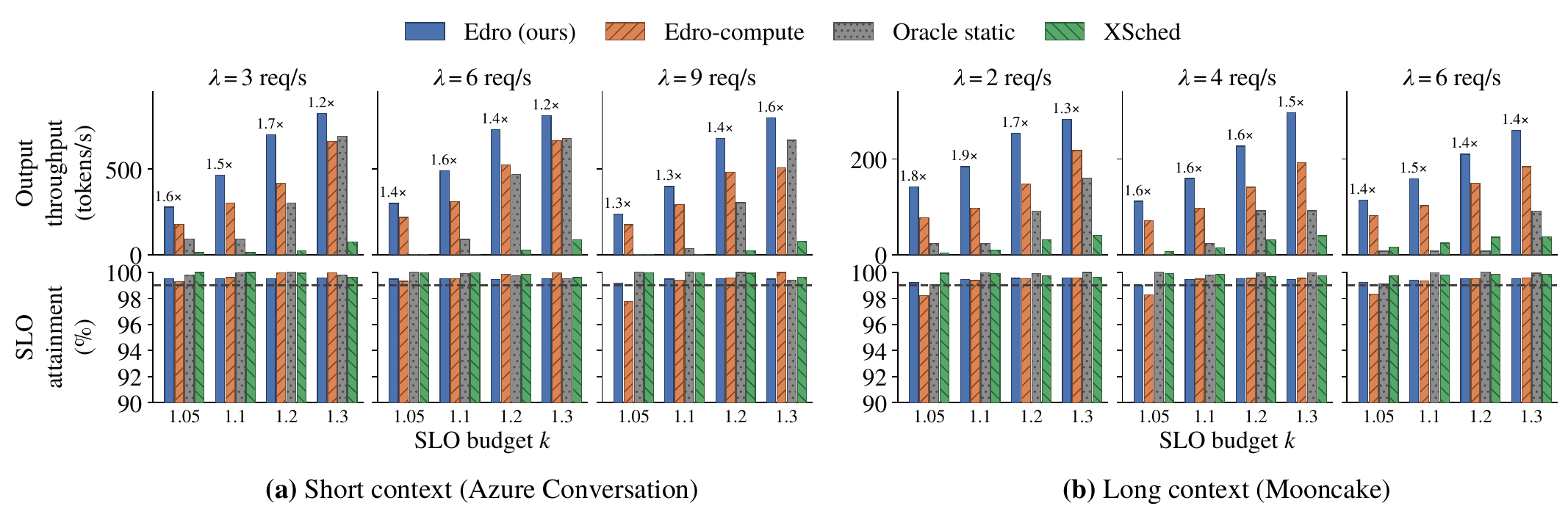}
\caption{End-to-end multi-model inference on H100. Labels show \sys's gain over \sys-compute; notation follows Figure~\ref{fig:eval:pd}.}
\label{fig:eval:multimodel}
\end{figure*}%
}

\subsection{Experimental Setup}
\label{sec:eval:setup}

\para{Hardware.}
\placeFigEvalPD
We conduct our main evaluations on an NVIDIA H100 80\,GB SXM GPU (132 SMs, 3.35\,TB/s peak HBM bandwidth), and evaluate generality on an NVIDIA A100 80\,GB PCIe GPU (108 SMs, 2.0\,TB/s peak HBM bandwidth) (\S\ref{sec:eval:generality}). For dynamic compute partitioning via CUDA green contexts, we select the background SM partition from 18 candidate sizes on H100, $B \in \{2, 4, 8, 16, 24, 32, \dots, 128\}$ SMs (and 11 sizes up to 72 SMs on A100), and allocate the remaining SMs to the primary workload.

\para{Workloads.}
We pair a latency-critical primary workload with a continuously queued (saturated) background workload that always has work available to utilize spare GPU capacity. Following prior LLM co-location systems~\cite{muxwise,harli,semipd,nexus}, we run an unmodified stock SGLang instance~\cite{sglang} with CUDA graphs enabled as the primary workload. In trace-driven experiments, primary requests arrive as a Poisson process at rate $\lambda$ drawn from two production traces: short-context \emph{Azure Conversation}~\cite{splitwise} ($\lambda \in \{3, 6, 9\}$\,req/s) and long-context \emph{Mooncake}~\cite{mooncake} ($\lambda \in \{2, 4, 6\}$\,req/s). 

We evaluate three co-location scenarios:
\begin{itemize}
\item \textbf{Prefill--decode co-location:} Decoding paired with prefill of the same model (Qwen3.5-9B on H100; Qwen3-8B on A100).
\item \textbf{Background fine-tuning:} Qwen3.5-9B decoding paired with background LoRA fine-tuning of Qwen3.5-4B.
\item \textbf{Multi-model inference:} End-to-end Qwen3.5-9B serving paired with offline batch inference of Qwen3.5-4B.
\end{itemize}

\para{Metrics.}
Following prior LLM serving systems~\cite{muxwise,sarathi,semipd,bullet}, we evaluate workload performance as follows:
\begin{itemize}
\item \textbf{Primary workload SLO:} We use time-between-tokens (TBT) as the latency metric for the primary workload. At each arrival rate $\lambda$, we set the per-step TBT latency target to $T_{\text{SLO}} = k \times \text{P99}_{\text{standalone}}(\lambda)$, where $\text{P99}_{\text{standalone}}(\lambda)$ is the P99 TBT when the primary workload runs alone on the full GPU, and evaluate slowdown budgets $k \in \{1.05, 1.10, 1.20, 1.30\}$ (5\% to 30\% slowdown). We define SLO attainment as the fraction of decode steps with $\text{TBT} \le T_{\text{SLO}}$, so meeting the 99\% attainment target is equivalent to keeping $\text{P99 TBT} \le T_{\text{SLO}}$. For end-to-end serving in multi-model inference, we additionally verify that time-to-first-token (TTFT) remains comparable to the baselines.
\item \textbf{Background throughput:} We report background throughput in tokens/s: prefill tokens/s for prefill--decode co-location, training tokens/s for LoRA fine-tuning, and output tokens/s for multi-model batch inference.
\end{itemize}

\para{Baselines.}
In our end-to-end evaluation (\S\ref{sec:eval:e2e}), we compare \sys against three classes of baselines:
\begin{itemize}
\item \textbf{Dynamic compute partitioning:} MuxWise~\cite{muxwise} for \emph{prefill--decode co-location} and Harli~\cite{harli} for \emph{background fine-tuning}. Because MuxWise's public release implements only a simplified batch-size lookup table, we faithfully re-implement the full algorithm from the paper in SGLang (offline profiling, model fitting, and contention guards). For \emph{multi-model inference} (where no prior baseline performs dynamic compute partitioning because co-locating two bandwidth-bound inference workloads is typically avoided), we compare against \sys-compute, which runs \sys's controller with the memory gate always open.
\item \textbf{Temporal sharing:} Alternating the two workloads in time using XSched~\cite{xsched} to switch and preempt. The background workload runs only after the primary workload finishes a step and remaining SLO slack permits.
\item \textbf{Oracle static partitioning:} The hindsight-optimal fixed partition over the trace maximizing background throughput under the SLO (allocating zero background SMs if no non-zero partition meets it).
\end{itemize}

We exclude kernel-level scheduling baselines~\cite{orion,tgs,tally,lithos,zipbatch} because disabling CUDA graphs alone degrades decode tail latency by 2--4$\times$ (\S\ref{sec:chal:sensing}), violating all evaluated SLO budgets even without a co-running workload.

For fairness, \sys and all baselines use identical memory reservations and identical background kernels (\S\ref{sec:impl}), and all spatial-sharing baselines use the same green-context mechanism and candidate partitions $B$. Baselines run without the sensor and have access to all 132 SMs on H100 (108 on A100), whereas \sys reserves 2 SMs for the sensor and runs workloads on the remaining 130 SMs (106 on A100).

\subsection{End-to-End Evaluation}
\label{sec:eval:e2e}

\para{Case study 1: Prefill--decode co-location.}
\placeFigEvalTraining
Figure~\ref{fig:eval:pd} shows background prefill throughput and primary workload SLO attainment across both traces, arrival rates, and SLO budgets in prefill--decode co-location. Overall, \sys improves prefill throughput by 1.1--2.7$\times$ on Azure Conversation and 1.4--3.0$\times$ on Mooncake over MuxWise, 1.2--12.1$\times$ over oracle static partitioning (where non-zero), and 1.1--8.2$\times$ over XSched, while meeting the 99\% SLO attainment target across all configurations.

Notably, in the bottom panels of Figure~\ref{fig:eval:pd}, the baselines often show higher SLO attainment than the 99\% target. Because compute partitions are discrete, moving to the next larger partition would violate the SLO, forcing the baselines to stay overly conservative. In contrast, \sys's continuous threshold $\theta$ matches the 99\% target more closely to achieve higher background throughput without violating the SLO.

This improvement comes from how each approach uses idle GPU capacity while managing bandwidth contention. Because the primary decoding workload is bandwidth-bound, it leaves substantial compute resources idle during each step. Spatial sharing baselines (MuxWise and oracle static partitioning) can give prefill only a small share of these idle compute resources to avoid bandwidth interference. In contrast, \sys safely allocates much more compute resources to prefill and only throttles its memory accesses during bandwidth contention.

Temporal sharing falls further behind because it cannot make use of idle compute during a decode step. Instead, it runs the background workload only in the remaining slack after each step finishes. Under tight SLO budgets, this slack barely covers preemption and switching overhead, leaving almost no time for the background workload.

\para{Case study 2: Background fine-tuning.}
\placeFigEvalMultiModel
Figure~\ref{fig:eval:training} shows results when co-locating primary Qwen3.5-9B decoding with background Qwen3.5-4B LoRA fine-tuning across both traces. Overall, \sys improves fine-tuning throughput by 1.1--4.3$\times$ on Azure Conversation and 1.2--2.4$\times$ on Mooncake over Harli~\cite{harli}, 1.2--15.0$\times$ over oracle static partitioning, and 3.8--23.1$\times$ over XSched, while meeting the 99\% SLO attainment target across all configurations.

Unlike prefill--decode co-location, LoRA fine-tuning runs on a PyTorch training stack with diverse compiler-generated forward and backward kernels, and produces heavy global memory write traffic to store activations and gradients. \sys's PTX rewriter automatically instruments all of these training kernels without code changes. By throttling both read and write traffic at microsecond granularity, \sys avoids aggressively shrinking the compute partition or pausing the training workload as in Harli~\cite{harli}.

\para{Case study 3: Multi-model inference.}
Prior spatial-sharing systems rarely co-locate two independent LLM inference workloads under tight latency SLOs (relying instead on temporal sharing~\cite{prism} or coarse static partitioning~\cite{muxserve}). This is because decode phases of the background workload can contend heavily for memory bandwidth and severely degrade tail latency. 

In this case study, we evaluate \sys in this challenging setting with both workloads running end-to-end inference, pairing primary Qwen3.5-9B serving (handling both prefill and decode) with background Qwen3.5-4B batch inference. This also demonstrates that \sys generalizes beyond decode-only primary workloads.

Figure~\ref{fig:eval:multimodel} shows that \sys makes this co-location viable across both traces. Overall, \sys achieves 1.2--1.9$\times$ higher batch inference throughput than \sys-compute, 1.2--27.3$\times$ higher than oracle static partitioning, and at least 5.7$\times$ higher than XSched, while meeting the 99\% SLO attainment target across all configurations and keeping the primary workload's P99 TTFT within 0.8--1.2$\times$ of the baselines.

Because both workloads alternate between compute-intensive prefill and bandwidth-intensive decode phases, their memory traffic and contention patterns vary substantially over time. Without direct bandwidth control, compute partitioning baselines must restrict the background workload to a tiny compute share due to the worst-case bandwidth-heavy phases. In contrast, \sys safely grants a larger compute partition and throttles background memory accesses only when contention occurs at microsecond granularity. 

Meanwhile, when the primary workload runs compute-intensive prefill, the controller automatically backs off the background workload and allocates most compute capacity to the primary workload, keeping TTFT comparable to the baselines.

\subsection{On-GPU Bandwidth Control}
\label{sec:eval:within}

To isolate \sys's on-GPU bandwidth control mechanism from the host-side policy (\S\ref{sec:policy}) and explain the source of the end-to-end gains in \S\ref{sec:eval:e2e}, we fix the load conditions to Qwen3.5-9B decoding (batch size 16, context length 4096) co-running with background Qwen3.5-9B prefill (chunk size 8192). Instead of running the controller, we directly sweep $(B, \theta)$ configurations and select the one that maximizes background throughput while meeting slowdown budget $k$, compared against compute-only partitioning (sweeping $B$ only, representing the upper bound for any step-level compute partitioning). Each configuration is measured over a 20\,s window ($\ge$1,200 decode steps) and averaged across repeated runs.

\subsubsection{SLO-Preserving Throughput Gains}
\label{sec:eval:pareto}

\begin{figure}[!htb]
\centering
\includegraphics[width=\columnwidth]{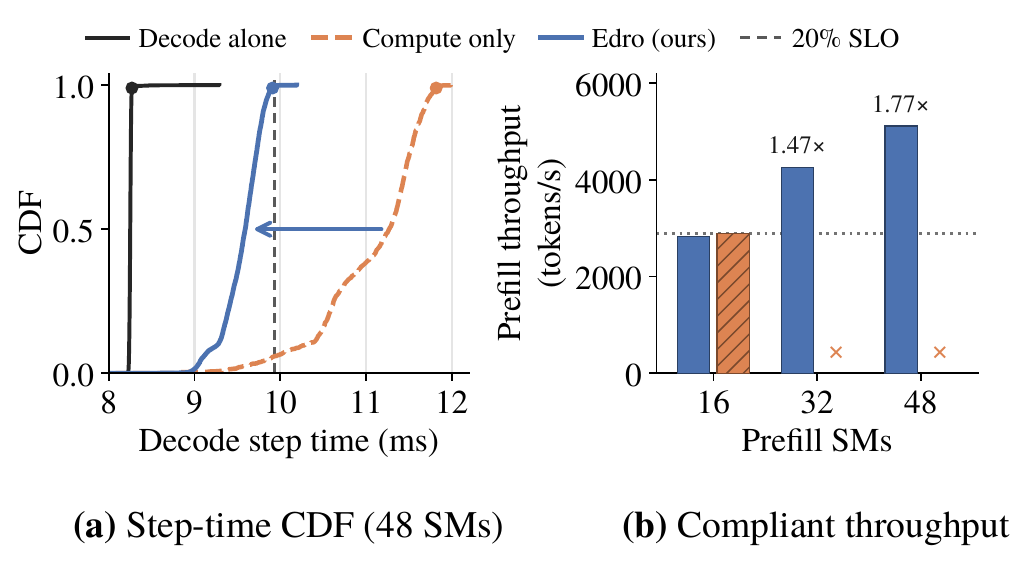}
\caption{Within-step control under $k = 1.2$. (a) Decode step-time CDF at $B = 48$ SMs (dots: P99). (b) Prefill throughput across $B$ ($\times$: SLO violated; labels: gain over best compute-only partition of 16 SMs).}
\label{fig:eval:s621}
\end{figure}

Figure~\ref{fig:eval:s621} compares \sys against compute-only partitioning under a 20\% slowdown SLO ($k = 1.2$). As shown in Figure~\ref{fig:eval:s621}(a), co-running prefill on 48 SMs without bandwidth control slows down decode step times above the SLO and introduces large step-to-step variance. By throttling contention at microsecond granularity, \sys reduces this variance and keeps the entire distribution within the SLO.

Across partitions (Figure~\ref{fig:eval:s621}(b)), compute-only partitioning can allocate at most 16 SMs to prefill under this SLO, as allocating 32 and 48 SMs will increase decode P99 latency by 24\% and 43\%. In contrast, by selecting the largest contention threshold $\theta$ that meets the SLO, \sys keeps decode P99 within 20\% slowdown on both 32 and 48 SMs, improving prefill throughput by $1.47\times$ and $1.77\times$ over the best compute-only partition.

\begin{figure}[!htb]
\centering
\includegraphics[width=0.92\columnwidth]{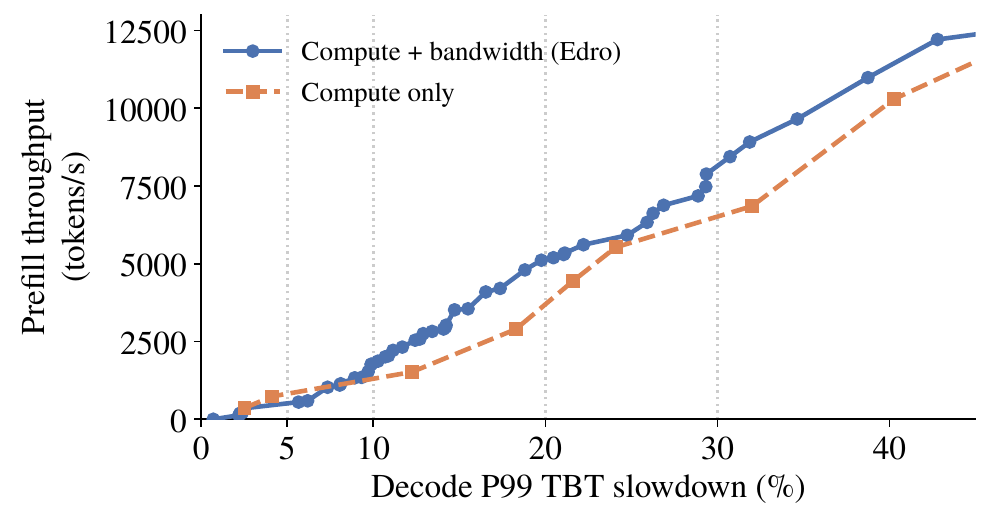}
\caption{Throughput--latency Pareto frontier of \sys versus compute-only partitioning on H100 (\S\ref{sec:eval:within} setup).}
\label{fig:eval:pareto}
\end{figure}

Figure~\ref{fig:eval:pareto} compares the resulting throughput--latency Pareto frontiers across all slowdown budgets. At 5\% slowdown, \sys achieves lower background throughput than compute partitioning alone ($0.62\times$) because reserving 2 SMs for the sensor consumes part of this tight budget. At 10\%, 20\%, and 30\% slowdown, \sys achieves $2.41\times$, $1.77\times$, and $1.43\times$ higher background throughput, respectively. 

This also explains why \sys still achieves its largest gains at tight slowdown budgets like $k = 1.05$ in end-to-end serving (\S\ref{sec:eval:e2e}). Because the end-to-end SLO is defined over the entire trace's P99 latency, only the heaviest steps are limited to the tightest slowdown, while most steps have smaller batch sizes and can tolerate larger slowdowns, where \sys achieves much higher throughput.

Figure~\ref{fig:eval:pareto} quantitatively separates the two sources of \sys's throughput gain observed in \S\ref{sec:eval:e2e}. First, because each compute partition requires capturing its own CUDA graph in GPU memory, compute-only partitioning can only support a few coarse partitions, whereas \sys's continuous threshold $\theta$ can closely match any slowdown budget. Second, even after linearly interpolating between discrete compute partitions on both curves to remove this granularity effect, \sys still achieves $1.38\times$, $1.39\times$, and $1.25\times$ higher background throughput at 10\%, 20\%, and 30\% slowdown, respectively. This remaining gain reflects the pure benefit of granting the background workload a larger compute partition and throttling its memory traffic only during contention.

\subsubsection{Contention Avoidance}
\label{sec:eval:reaction}

\begin{figure}[!htb]
\centering
\includegraphics[width=0.95\columnwidth]{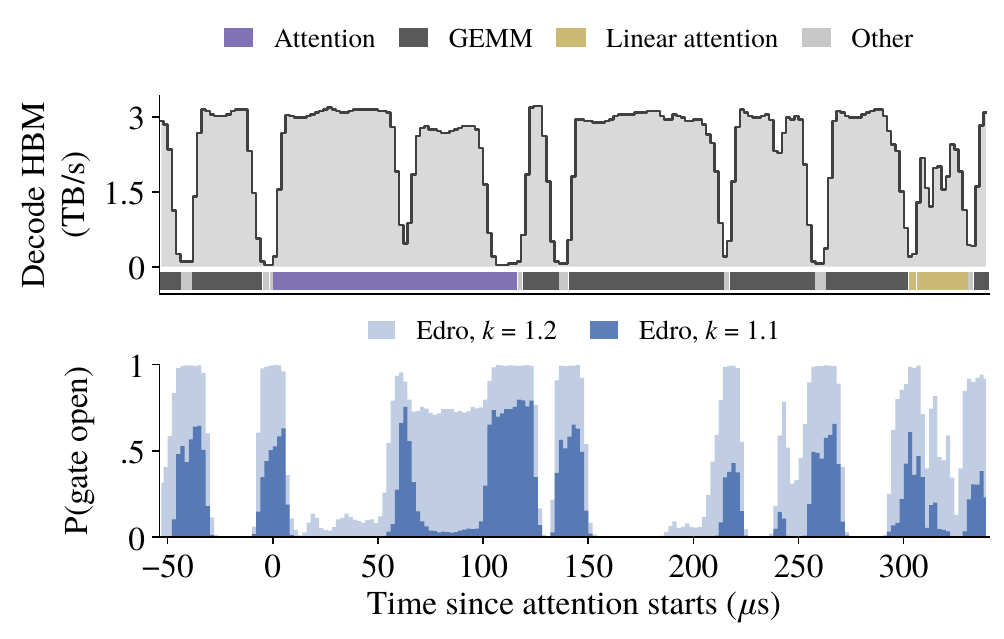}
\caption{Gate behavior across one Transformer layer ($B = 48$ SMs, averaged over $\sim$3,000 steps). Top: standalone decode HBM bandwidth and kernel timeline. Bottom: gate-open fraction under $k = 1.2$ (light) and $k = 1.1$ (dark).}
\label{fig:eval:s622}
\end{figure}

Figure~\ref{fig:eval:s622} shows how \sys reacts to bandwidth fluctuations within a step across one Transformer layer. The gate automatically closes during bandwidth contention, and opens during low-bandwidth periods such as brief inter-kernel gaps, lightweight operators (e.g., linear attention), and low-pressure phases within attention. \sys is able to track these short windows because its mechanism reacts within microseconds.

Moreover, adjusting $\theta$ can directly control the gate's aggressiveness under different SLOs. In this example, under a 20\% slowdown budget, the gate opens across wider intervals for higher throughput, whereas under a 10\% slowdown budget, the gate opens mainly in the deepest bandwidth gaps to protect the primary workload.

\subsubsection{Control Granularity}
\label{sec:eval:period}

\begin{figure}[!htb]
\centering
\includegraphics[width=0.92\columnwidth]{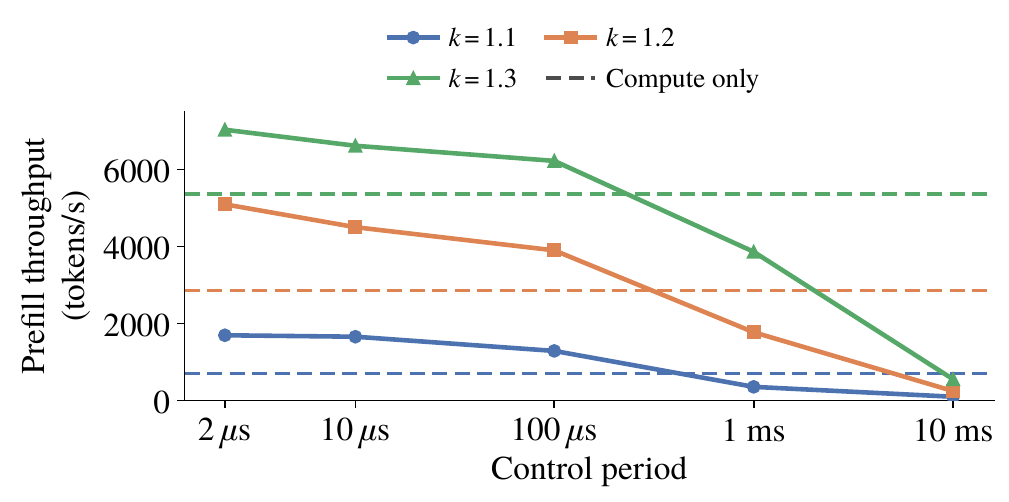}
\caption{Prefill throughput versus sensor and gate's update period on H100 ($B = 48$ SMs). Solid curves meet each slowdown budget $k$. Dashed lines show the best compute-only partition.}
\label{fig:eval:period}
\end{figure}

To quantify the importance of microsecond-scale control, Figure~\ref{fig:eval:period} varies the sensor and gate's update period from \sys's native $\sim$2\,\textmu s up to 10\,ms. At 100\,\textmu s, background throughput already drops by 12--24\%, as the mechanism cannot detect short low-bandwidth windows and reacts late to contention. At millisecond-scale, the throughput drops by 45--79\% of \sys's original throughput, as the gate cannot react to intra-step contention at all. These results highlight the importance of matching the control timescale with bandwidth demand fluctuations (\S\ref{sec:bg:obs}).

\subsection{Performance Model Analysis}
\label{sec:eval:predictor}

\sys relies on fitted models (\S\ref{sec:policy:controller}) to predict primary workload P99 step time $Q_B(\theta, s)$ and background throughput $P_B(\theta, s)$ across candidate configurations $(B, \theta)$. We evaluate both predictors on held-out validation traces across all scenarios, candidate partitions, and a set of contention thresholds. For $Q_B(\theta, s)$, 1.06--1.53\% of held-out steps exceed the predicted P99 latency, closely matching the 1\% target. For $P_B(\theta, s)$, predicted background throughput stays within 2--14\% of the measured throughput over held-out windows. This accuracy is sufficient to rank candidate configurations, while smaller variations are tolerated by keeping the current partition within the prediction error (\S\ref{sec:policy:controller}).

\subsection{Generalizability}
\label{sec:eval:generality}

Beyond the diverse primary and background workloads evaluated in \S\ref{sec:eval:e2e}, we also evaluate prefill--decode co-location on an NVIDIA A100 80\,GB PCIe GPU with Qwen3-8B, a standard dense Transformer model, to show that \sys generalizes across GPU generations and model architectures.

\begin{figure}[!htb]
\centering
\includegraphics[width=0.98\columnwidth]{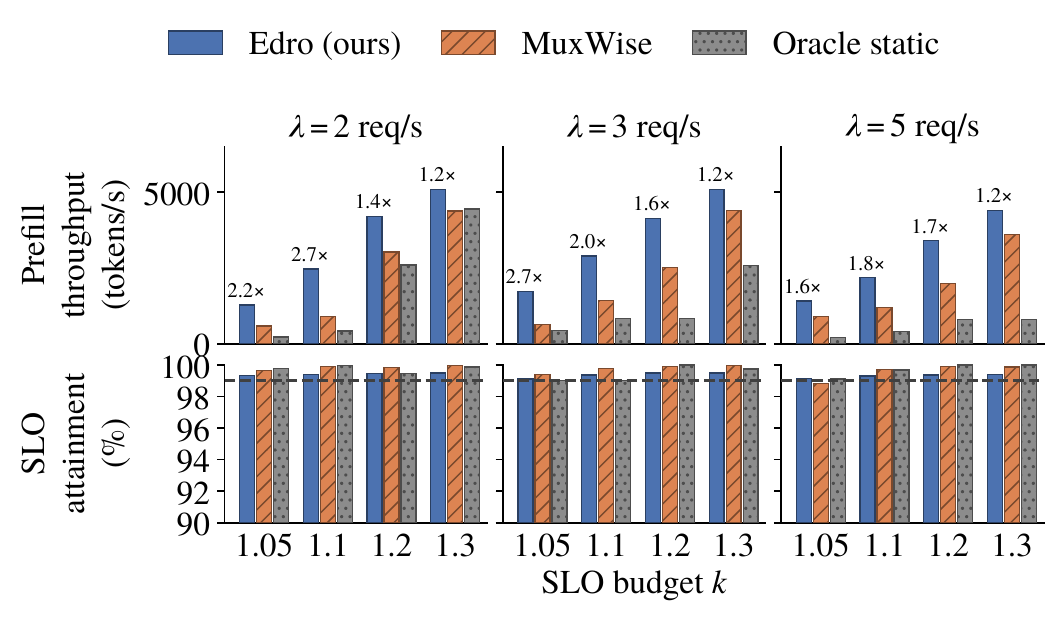}
\caption{End-to-end prefill--decode co-location of Qwen3-8B on A100 (Azure Conversation). Labels show \sys's gain over MuxWise.}
\label{fig:eval:a100}
\end{figure}

Figure~\ref{fig:eval:a100} shows results on the Azure Conversation trace at $\lambda \in \{2, 3, 5\}$\,req/s across all four SLO budgets. Overall, \sys improves background prefill throughput by 1.2--2.7$\times$ over MuxWise and 1.1--7.0$\times$ over oracle static partitioning, while meeting the 99\% SLO attainment target across all configurations.

\subsection{System Overheads}
\label{sec:eval:overhead}

\begin{table}[!htb]
\centering
\footnotesize
\renewcommand{\arraystretch}{0.95}
\setlength{\tabcolsep}{4pt}
\begin{tabular}{@{}lc@{}}
\toprule
\textbf{Component} & \textbf{Overhead} \\
\midrule
Sensor footprint (2 SMs) & +0.91\% P99 TBT \\
Open gate, GEMM & +1.4\% kernel time \\
Open gate, attention (FlashInfer) & $\le$0.3\% kernel time \\
Closed-gate residual impact & +0.18\,pp P99 TBT \\
Offline profiling (per scenario) & 2.5--4\,GPU-h \\
\bottomrule
\end{tabular}
\caption{Runtime and offline overheads of \sys on H100.}
\label{tab:eval:overhead}
\end{table}

\para{Runtime overheads.}
As summarized in Table~\ref{tab:eval:overhead}, reserving 2 SMs for the sensor and issuing uncached 8-byte probes consumes at most 0.007\% of peak HBM bandwidth ($\le 0.24$\,GB/s), increasing standalone primary workload P99 TBT by only +0.91\%. For the memory gate, asynchronous pipelined checks (\S\ref{sec:mech:gate}) add minimal open-gate overhead to background CUTLASS GEMMs (+1.4\%) and FlashInfer attention ($\le$0.3\%), while paused warps under a closed gate leave negligible residual impact on primary workload P99 TBT (+0.18\,pp).

\para{Offline instrumentation and profiling.}
PTX rewriting runs once per kernel on first load or JIT compilation (adding milliseconds per kernel) and caches rewritten binaries on disk so later runs incur no rewriting overhead. Collecting the co-run profile table across candidate partitions and sampled $\theta$ values takes 2.5--4 GPU-hours per scenario on H100, and model fitting completes on the CPU within minutes, comparable to compute-partitioning systems such as MuxWise and Harli ($\sim$2 GPU-hours in our setup).

\section{Discussion}
\label{sec:discussion}

\para{Multi-priority co-location and multi-GPU deployment.}
\sys extends naturally beyond one primary and one background workload on a single GPU. Supporting multiple background priority tiers only requires assigning increasing contention thresholds ($\theta_1 < \theta_2 < \dots$) so lower-priority workloads yield earlier under lighter contention. 

In multi-GPU tensor- or expert-parallel serving, each GPU has an independent memory subsystem, allowing \sys to run locally without cross-GPU coordination while automatically reclaiming low-bandwidth windows during collective communication and straggler waits (\S\ref{sec:bg:obs}).

\para{Other shared resources.}
Although \sys targets memory bandwidth, its design pattern of real-time contention sensing and workload-side throttling extends to other shared GPU resources. For example, probing latency on shared interconnects (e.g., NVLink or PCIe) or monitoring GPU clock drops can use the same feedback loop to mitigate link congestion and power-cap throttling.

\para{Hardware bandwidth control.}
Modern datacenter GPUs lack dynamic memory bandwidth QoS because GPU memory controllers optimize for peak throughput via techniques such as request coalescing and row-buffer scheduling, which conflict with enforcing per-workload priorities or rate limits. Vendors have therefore favored simpler static partitioning such as MIG~\cite{mig}.

If future GPUs introduce native hardware bandwidth controls, they would eliminate \sys's sensor and PTX-rewriting overheads and enforce isolation even for closed-source libraries and uncooperative tenants. In the meantime, given these hardware tradeoffs and the large base of deployed GPUs, \sys provides a practical software alternative today, and its resource allocation policy (\S\ref{sec:policy}) transfers directly to any future hardware knob.

\section{Related Work}
\label{sec:related}

Beyond the GPU bandwidth-control and co-location approaches compared in \S\ref{sec:bg:existing} (Table~\ref{tab:bg:comparison}), \sys relates to three broader areas.

\para{LLM serving and GPU co-location.}
Splitwise~\cite{splitwise} and Mooncake~\cite{mooncake} disaggregate prefill and decode onto separate instances to avoid phase interference, whereas Prism~\cite{prism} shares GPU memory capacity elastically via memory ballooning. Within a single GPU, WindServe~\cite{windserve}, Nexus~\cite{nexus}, and Bullet~\cite{bullet} similarly co-locate complementary workloads using CUDA streams or dynamic compute partitioning. These systems manage request scheduling, memory capacity, and compute allocation, and are complementary to \sys's bandwidth control.

\para{GPU preemption and binary instrumentation.}
To bound tail latency, REEF~\cite{reef}, XSched~\cite{xsched}, and Hummingbird~\cite{hummingbird} provide microsecond-scale preemption across concurrent tasks, pausing entire kernels rather than throttling memory traffic inside running kernels. On the binary-instrumentation side, Tally~\cite{tally} rewrites PTX to inject thread-block slicing and preemption, and gpu\_ext~\cite{gpuext} leverages PTX rewriting for extensible GPU OS policies via eBPF. \sys builds on similar PTX-rewriting techniques for transparent deployment, repurposing them to insert contention-driven memory gates.

\para{Memory bandwidth isolation and congestion control.}
On CPUs, systems such as MemGuard~\cite{memguard} enforce per-core bandwidth budgets using hardware performance counters (unlike commodity GPUs, which lack such counters or dynamic hardware throttling, \S\ref{sec:bg:existing}). In networking, delay-based congestion control~\cite{vegas,dx,timely,copa,swift} infers congestion from queueing delay without switch feedback, and scavenger transports~\cite{nice,ledbat,proteus} make background flows yield quickly to foreground traffic. \sys adapts these congestion-control principles to achieve microsecond-scale bandwidth control in software on commodity GPUs.

\section{Conclusion}
\label{sec:conclusion}

We presented \sys, a serving system featuring microsecond-scale memory bandwidth control on shared datacenter GPUs. Its on-GPU bandwidth control mechanism combines a persistent contention sensor with a PTX-injected memory gate to throttle workloads' memory traffic during contention peaks, while remaining transparent and compatible with CUDA graphs. Above this mechanism, \sys's host-side resource allocation policy jointly adapts the compute partition and contention threshold across serving steps. Across prefill--decode co-location, background fine-tuning, and multi-model inference on H100 and A100 GPUs, \sys improves background throughput by up to 4.3$\times$ over dynamic compute-partitioning baselines while consistently meeting the primary workload's SLO.

\newpage
\bibliographystyle{plain}
\bibliography{refs}

\end{document}